\documentclass[fleqn,10pt]{wlscirep}
\usepackage[utf8]{inputenc}
\usepackage[T1]{fontenc}

\usepackage[utf8]{inputenc}
\usepackage[T1]{fontenc}
\usepackage{algorithm} 
\usepackage{algpseudocode} 
\usepackage{amsmath} 
\usepackage{multirow} 
\usepackage{tikz} 
\usepackage{url}
\usepackage{hyperref}
\usetikzlibrary{shapes.geometric, arrows, positioning}

\usepackage[mathlines]{lineno} 
\modulolinenumbers[2]

\title{Simulating Non-Linear Epidemic Dynamics: An Agent-Based Evaluation of Intervention Strategies and Metapopulation Interactions}

\author[1,*]{Paweł B. Raif}
\author[2,3]{Janusz A. Starzyk}
\author[4,*]{Przemysław Stokłosa}
\author[5,*]{Marcin Kowalik}
\author[6,*]{Renata Suchanek-Raif}

\affil[1]{Silesian University of Technology, Department of Medical Informatics and Artificial Intelligence, Zabrze, Poland}

\affil[2]{Ohio University, Athens, OH, USA}
\affil[3]{University of Information Technology and Management, Rzeszów, Poland}

\affil[4]{Institute of Management and Information Technology, Bielsko-Biała, Poland}

\affil[5]{Rzeszów University of Technology, Rzeszów, Poland}

\affil[6]{Silesian Medical University, Katowice, Poland}

\affil[*]{pawel.raif@polsl.pl}

\begin{abstract}
This article presents the results of simulation studies evaluating various interventions designed to limit the spread of COVID-19. The simulations were carried out using an agent-based model. We describe the architecture of the multi-agent simulation system we developed, outline the key assumptions underlying our models, and present a series of computational experiments. Specifically, we report on four experiments illustrating different trajectories of virus transmission depending on the interventions applied and the configuration of the population.
Our aim is to build a system that enables in-silico exploration of possible epidemic scenarios, especially those that are not obvious or easily predictable, and therefore difficult to capture with other modeling approaches. Visualizations of the simulation results are available as Supplementary Material. \\ 


\end{abstract}

\begin{document}

\flushbottom
\maketitle

\thispagestyle{empty}

\section*{Introduction}

Computer simulations are a constitute a fundamental in modern science, allowing researchers to model and analyze complex phenomena that are difficult, unethical, costly, or impossible to study under laboratory conditions \cite{staufferNewtonMandelbrotPrimer1996b}. In particular, simulations of complex systems have proven to be highly valuable for several reasons.

First, it is typically impossible to perform large-scale experiments on systems such as national power grids, economic structures, or social institutions. For example, one cannot simply shut down a large section of an energy network to observe how the entire system responds. Consequently, knowledge about the behavior of such systems can be gained only when unexpected events occur—such as a nationwide blackout—or through carefully designed simulations. Simulations thus provide a means of identifying critical points and vulnerabilities within these systems.

Second, simulations play a crucial role in assessing risks associated with unpredictable system failures and in identifying system weaknesses that may lead to catastrophic outcomes. They allow researchers to explore and visualize a range of possible scenarios and to evaluate their potential impact. One of the key advantages of simulation-based approaches is the enabling counterfactual experiments(the “what-if” analysis)—that would be infeasible or unethical in real-world settings. For instance, different intervention strategies - such as lockdown policies – can be tested on the same virtual population without exposing real communities to harm.

Among the principal tools used for computer-based analyses of such systems are agent-based simulations (ABS). Complex systems are often naturally represented as networks (graphs), which provide a flexible and expressive framework for modeling interactions in the physical, biological, economic, and social domains. In this context, agent-based models offer a powerful approach for capturing heterogeneous behaviors and local interactions, thereby enabling a deeper understanding of emergent dynamics and facilitating the evaluation of intervention strategies in a controlled, virtual environment.

The practical relevance of such approaches has been clearly demonstrated in epidemiological modelling. Results of epidemiological modelling assessing the potential impact of various public health interventions aimed at reducing the transmission of COVID-19 were presented in \cite{fergusonReport9Impact2020}[41]. This study proved to be of substantial practical importance, informing policymaking in several countries. The Epidemiological Simulation System \cite{eubankNetworkBasedModels2005}[36] introduces a network-based model of disease spread and enables the analysis of epidemic dynamics within a social network framework. The study describes the construction of such networks, their structural properties, and the influence of network parameters on disease dynamics.

A comprehensive review of epidemic processes is provided in \cite{pastor-satorrasEpidemicProcessesComplex2015}[37], outlining key theoretical approaches along with their underlying assumptions and limitations. Mathematical modelling techniques discussed in \cite{kissIntroductionNetworksDiseases2017}[38] contribute to the development of effective policies aimed at mitigating the impact of infectious diseases. These approaches also enhance understanding of the relationships between different modelling paradigms, their assumptions, and the development of unified mathematical frameworks.

In many cases, epidemiological models integrate concepts from graph theory, stochastic processes, probability theory, dynamical systems, and statistical physics. The metapopulation simulations presented in \cite{ajelliComparingLargescaleComputational2010}[39] employ the Global Epidemic and Mobility (GLEM) model, which is based on high-resolution census data, and compare its results with those obtained from both agent-based and stochastic metapopulation models.

Effective epidemic models that aim to identify successful intervention strategies must account for social structure and mixing patterns. Contact patterns play a crucial role in transmission dynamics, particularly in models that rely on contact rates to describe the spread of infectious diseases. Consequently, the construction of reliable epidemiological models depends on access to validated social data. In this context, \cite{premProjectingSocialContact2017}[40] provides empirically validated approximations of age- and location-specific contact rates for 152 countries.

\subsection*{Agent-Based Models}

Agent-based models (ABMs) and system dynamics models (SDs) are both widely used to simulate complex systems, but they differ fundamentally in their approach. ABMs adopt a bottom-up perspective, while SDs rely on a top-down methodology. ABMs allow for a greater level of detail (granularity)\cite{pageModelThinkerWhat2018}, and presents an accessible introduction to various modeling paradigms (including ABM and SD), emphasizing the role of model diversity. Agent-based models allow for computer simulations based on the autonomous behavior of heterogeneous agents whose interactions generate emergent macro-level behavior. System dynamics models use feedback loops, accumulations (stocks), flows (rates of change), and time delays to capture how complex systems evolve over time. Compartmental models such as SIR or SIRS \cite{keelingModelingInfectiousDiseases2008} are classic examples of SDs.

ABMs explicitly model individual “agents” (which can represent people, organizations, animals, and more), the behavioral rules that govern their actions, and their interactions with one another and with the environment. The model is built up by defining a set of rules for each agent’s behavior. This makes ABMs particularly well-suited to systems in which overall behavior is driven by diversity and interaction among components, heterogeneity, adaptation, and network effects, such as crowd movement, market dynamics, or the spread of infectious diseases.

\begin{table}[H]
    \centering
    \small 
    \renewcommand{\arraystretch}{1.5} 
    \caption{Key differences between agent-based and system dynamics models.}
    \label{tab:abm_vs_sd}
    \begin{tabular}{lp{5cm}p{5cm}}
        \toprule
        Feature & Agent-Based Models (ABM) & System Dynamics (SD) \\
        \midrule
        Perspective	& Bottom-up (micro)	& Top-down (macro) \\
        Focus &	Individual agents and their interactions & Aggregate flows and feedback loops \\
        Granularity	& High (individual-level detail) & Low (aggregate-level detail) \\ 
        Emergence & Key feature; complex behavior arises from simple rules & Less of a focus; behavior is driven by defined feedback loops \\
        Ideal for & Situations where individual behavior and heterogeneity are important (e.g., social networks, traffic jams) & Strategic and policy analysis where aggregate trends are the focus (e.g., long-term economic forecasting, supply chain analysis) \\
        \bottomrule
    \end{tabular}
\end{table}

The ABM methodology does not require full knowledge of the system structure, nor of global variables and their interdependencies. Instead, it specifies how individual agents behave under certain assumptions, places them in a defined environment, and allows them to interact and communicate. By observing these interactions, one can study the global patterns that emerge. Agents can represent people, organizations, competing firms, ideas, innovations, or even components of technical systems \cite{ref_yt_Andrei_Borshchev_abm_}. A classic review article explaining ABM methodology and its applications is presented in \cite{bonabeauAgentbasedModelingMethods2002}[43].

Agent-based simulations are applied across many domains \cite{epsteinGrowingArtificialSocieties1996}\cite{steinbacherAdvancesAgentbasedModeling2021}, including social sciences, business, finance, medicine, and public health. In public health, such models have been used extensively to study pandemics and epidemic dynamics more broadly. Beyond infectious disease spread, ABMs have also been applied to the diffusion of behaviors, ideas, and innovations. A particularly interesting direction is the integration of ABMs with network science. 

In engineering, ABMs are employed to analyze the behavior of technical systems composed of multiple autonomous components that communicate, cooperate, or compete for resources. Examples include research on sensor networks, urban traffic modeling, and the development of novel approaches to artificial intelligence (e.g., agentic AI).

Several software platforms support ABM development. Notable examples include NetLogo\cite{Wilensky:1999}\cite{wilenskyIntroductionAgentbasedModeling2015}\cite{NetLogo}\cite{kimemiahmwangiTemporalAnalysisIoT2025} created by Uri Wilensky and widely used in research, and AnyLogic\cite{borshchevBigBookSimulation2013}, which enables multi-method modeling (ABM + SD + DES), commonly applied in business contexts. Antelmi et al. provide an overview and comparison of open-source, general-purpose ABM tools\cite{antelmiExperimentingAgentBasedModel2022}.

In recent years, Python-based ABM libraries have gained popularity due to their flexibility and integration with data science tools.
The most prominent frameworks currently under development include Mesa, a new open-source, Apache 2.0 licensed package, one of the most important ABM tools in Python \cite{Mesa_Python_ABM}\cite{masadMesaAgentBasedModeling2015}. Paper \cite{kazilUtilizingPythonAgentBased2020} explores how ABM can be implemented in Python using the Mesa framework, emphasizing its architecture, core components, and practical applications in building scalable and extensible simulations. The Mesa framework update \cite{terhoevenMesa3Agentbased2025} provides an overview of the latest developments in Mesa 3, including new features, improved usability, and enhancements that support more efficient and scalable agent-based simulations. Mesa-Geo is an extension of the Mesa that enables direct integration of GIS data into agent-based models, allowing users to import, manipulate, visualize, and export spatial information within ABM simulations\cite{wangMesaGeoGISExtension2022}. 
Complexity Explorer, an online learning platform developed by the Santa Fe Institute, provides a free tutorial titled “Agent-Based Models with Python: An Introduction to Mesa,” which introduces agent-based modeling using the Python library Mesa through hands-on coding exercises\cite{Mesa_SantaFe_Tutorial}. 

Commonly used tools for learning and applying agent-based modeling (ABM) include Python libraries such as AgentPy \cite{foramittiAgentPyPackageAgentbased2021} and PythonABM \cite{_PythonABM_}\cite{_PythonABM_github_}. AgentPy is an open-source framework that supports the development and analysis of agent-based models, particularly in interactive environments such as IPython and Jupyter notebooks. 
In addition to these practical resources, a widely cited introductory tutorial to agent-based modeling, covering both methodology and applications, is presented in \cite{macalTutorialAgentbasedModelling2010}.

\subsection*{Classical Compartmental Background}
The dynamics of infectious diseases are traditionally modeled using compartmental systems, such as the Susceptible-Infected-Recovered (SIR) model \cite{barratDynamicalProcessesComplex2008}. In this macro-level approach, the population is divided into three groups, and their transitions are governed by a system of ordinary differential equations:

\begin{equation}
\begin{aligned}
\frac{dS}{dt} &= -\beta S I \\
\frac{dI}{dt} &= \beta S I - \gamma I \\
\frac{dR}{dt} &= \gamma I
\end{aligned}
\end{equation}

where $\beta$ represents the transmission rate and $\gamma$ is the recovery rate. While these models are effective for predicting aggregate trends, they assume a well-mixed population and lack the granularity to capture individual heterogeneity and spatial interactions. To address these limitations, our work utilizes a bottom-up agent-based approach, as detailed in the following sections.

\section{Methods}

\subsection{Model Foundation}

Following the classic formulation by Epstein\cite{epsteinGrowingArtificialSocieties1996}, an agent-based model (ABM) is fully specified by three elements: the agents, their environment, and the rules governing their behavior and interactions. All outcomes of an experiment arise from the chosen model structure and parameter values.
In our case, the ABM consists of three main components: \textbf{(1) agent definitions, (2) environment definition, and (3) behavioral rules}. Simulations involve a population of agents moving randomly within the available environment and interacting with one another. Depending on the experimental assumptions, environmental settings, and agent characteristics, different scenarios can be generated.

\subsection{Formal Model Definition}

To provide a rigorous foundation for our simulations, we define the population as a set $A$ consisting of $N$ autonomous agents:

\begin{equation}\label{eq:agent_pop}
A = \{a_1, a_2, \ldots, a_N\}
\end{equation}

At any given time $t$, each agent $a_i$ is in one of the states of a predefined set $\mathcal{S}$.

Our model is based on the same epidemiological foundation as the SIRS model – the division of the population into three states: Susceptible (S), Infected (I), and Recovered (R):

\begin{equation}\label{eq:sirs_model}
\mathcal{S} = \{S, I, R\}
\end{equation}

The state of an agent $a_i$ at time $t$ can be denoted as $\mathcal{S}_i(t)$.

\subsection{Transition Logic and Rules}

\subsubsection{$S \rightarrow I$: Disease Transmission}

The probability $P_i(S \rightarrow I)$ that a susceptible agent $a_i$ becomes infected in a given time step can be described by a simple condition:

\begin{equation}\label{eq:si_transition}
P_i(S \rightarrow I) =
\begin{cases}
    \beta, & \text{if agent } a_i \text{ meets agent } a_j \text{ in state } I \\
    0, & \text{otherwise}
\end{cases}
\end{equation}

Where $\beta$ is the fixed probability of virus transmission during a meeting.

\subsubsection{$I \rightarrow R$: Recovery and Removal}

In our work, we use a deterministic model of infection duration. Each agent remains infected (state I) for a constant, predetermined period (n steps). This is a simplification compared to probabilistic models, where illness duration is treated as a random variable. In our approach, an agent simply exits the infectious state after n simulation steps, as expressed next. The core logic is as follows:

Transition $I \rightarrow R$ for agent $a_i$ occurs when:

\begin{equation*} 
(\mathcal{S}_i(t) = I) \land (t - t_{\text{infection}, i} \ge n)
\end{equation*}

The formal transition rule that defines the agent's state at the next time step $t+1$ is as follows.

\begin{equation}\label{eq:ir_transition}
\mathcal{S}_i(t+1) =
\begin{cases}
    R, & \text{if } \mathcal{S}_i(t) = I \land (t - t_{\text{infection}, i} \ge n) \\
    \mathcal{S}_i(t), & \text{otherwise}
\end{cases}
\end{equation}

Where:
\begin{itemize}
    \item $\mathcal{S}_i(t)$ is the state of agent $a_i$ at time $t$.
    \item $I$ is the 'Infected' state.
    
    \item $t$ is the current simulation time step.
    \item $t_{\text{infection}, i}$ is the time step at which agent $a_i$ became infected.
    \item $n$ is the fixed number of simulation steps defining the duration of the infection.
\end{itemize}

The state of agent $a_i$ in the next time step ($t+1$) will change to Recovered ($R$) if in the current time step ($t$) it is Infected ($I$) and at least $n$ steps have passed since its infection. If this condition is not met, its state remains the same as in step $t$.

One simulation time step corresponds to one day. This choice reflects the temporal scale of COVID-19 epidemiological processes, including incubation and infectious periods, and aligns with the resolution of available data.

\subsubsection{$R \rightarrow S$: Waning Immunity}

To account for the possibility of reinfection and the emergence of subsequent epidemic waves observed in real-world scenarios, our model incorporates a waning immunity mechanism. Unlike the standard SIR framework, an agent $a_{i}$ does not remain permanently immune. Instead, it stays in the Recovered ($R$) state for a constant duration of $\omega$ simulation steps.

The transition from Recovered back to Susceptible occurs when the time elapsed since recovery reaches this threshold:
\begin{equation}
(\mathcal{S}_{i}(t)=R) \wedge (t - t_{recovery,i} \geq \omega)
\end{equation}

The state of agent $a_{i}$ for the subsequent time step $t+1$ is updated according to the following rule:
\begin{equation}
\mathcal{S}_i(t+1) = \begin{cases} 
      S, & \text{if } \mathcal{S}_i(t) = R \wedge (t - t_{recovery,i} \geq \omega) \\
      \mathcal{S}_i(t), & \text{otherwise}
   \end{cases}
\end{equation}

\textbf{Where:}
\begin{itemize}
    \item $\mathcal{S}_{i}(t)$ is the state of agent $a_{i}$ at time $t$.
    \item $S$ is the 'Susceptible' state.
    \item $t$ is the current simulation time step.
    \item $t_{recovery,i}$ is the time step at which agent $a_{i}$ entered the Recovered state.
    \item $\omega$ is the fixed number of simulation steps defining the duration of immunity.
\end{itemize}

\subsection{Spatial Environment and Mobility}

\subsubsection{Environment}

Agents inhabit a \textbf{two-dimensional discrete space} represented as a 200×200 lattice. Movement is stochastic and occurs in single-step increments to one of the neighboring cells (von Neumann or Moore neighborhood, depending on the experiment). The \textbf{environment (ENV)} may contain static objects (e.g., obstacles) and dynamic fields (e.g., risk or contact intensity). However, the environment does not interact directly with agents and does not distribute resources; it serves solely as a spatial substrate for their movement. Upon reaching the boundary of the environment, an agent simply turns back.

\subsubsection{Agent}

Each agent is characterized by a set of attributes. The most relevant for epidemic dynamics include: epidemiological state (e.g., susceptible, exposed, infectious, recovered), infectiousness profile over time, mobility pattern, and compliance with interventions. A key driver of system behavior is \textbf{population density}, which strongly influences contact rates and therefore transmission dynamics.

If density is too low, then—given a certain level of agent mobility—interactions may occur so infrequently that the target phenomenon cannot be reproduced. We define \textbf{agent mobility} as the number of steps an agent can take in a single simulation tick. Conversely, if density is too high, the stochastic element of agent movement is reduced. In this situation, simulation outcomes become more predictable, and fewer interesting random effects emerge. In our experiments, parameters such as agent density and mobility were determined empirically.

Since the size of the 2D lattice may vary, we define \textbf{agent density} as the average number of agents per 100 cells (a 10×10 block) when analyzing different parameter configurations. The lattice is square or nearly square in shape; we do not employ environments with shapes that could distort agent movement (e.g., elongated rectangles, corners, or additional obstacles). In the experiments presented below, we assume agent mobility of 1 step per tick and agent density of 20 agents per 100 cells.

The settings of parameters such as \textbf{density} (number of agents per 100 cells) and \textbf{mobility} (number of steps per tick) jointly determine other epidemiological variables, such as infection duration or immunity duration. These factors are interdependent: for example, either density must be sufficiently high, or infected agents must remain contagious for a longer period—otherwise, the epidemic will die out.

Finally, \textbf{global parameters} (e.g., number of agents, lattice size, tick duration) determine the simulation’s temporal and spatial scales. These values are selected to balance biological realism with computational feasibility.

\subsubsection{Rules and Interactions}

Depending on the specific experiment, we make a set of assumptions that define the \textbf{rules governing agent and environment behavior}. Through appropriate parameter settings, these rules shape the simulation trajectory. They determine characteristics such as an agent’s movement pattern (random, directed, distance-restricted, etc.), movement speed, immunity, time since infection, current epidemiological status, and location. Environmental parameters are also defined, including size, shape, population, and other relevant features. The parameters used in our simulations are summarized in Table \ref{tab:parameters}).

The simulated population can also include agents with different parameter values. These agents form \textbf{subpopulations}, which may be distinguished by color or restricted to particular regions of the environment. More detailed information on the experimental rules and parameter settings is provided in the sections describing specific experiments.

\textbf{Example rules include:} agents move randomly but at a defined speed within the 2D environment; interactions occur only when agents occupy the same cell; infection may occur with a given probability or under additional conditions tied to the environment or agent attributes (for example, encounters between two susceptible agents are disregarded).

In our work, we employ a \textbf{deterministic model of infection duration:} each agent remains infected for the same, fixed period (n simulation steps). This constitutes a simplification compared to probabilistic models, in which illness duration is modeled as a random variable.

\begin{table}[h]
\centering
\caption{Key parameters and mathematical constants of the formal SIRS agent-based model.}
\label{tab:model_parameters}
\begin{tabular}{@{}lll@{}}
\toprule
\textbf{Symbol} & \textbf{Parameter} & \textbf{Mathematical/Simulation Description} \\ \midrule
$N$ & Population size & Total number of agents $a_i \in A$. \\
$g$ & Grid size & Dimensions of the 2D lattice environment ($200 \times 200$). \\
$m$ & Mobility & Number of spatial steps per simulation tick. \\
$\beta$ & Transmission rate & Probability of $S \rightarrow I$ transition during contact. \\
$n$ & Infection period & Fixed steps for the deterministic $I \rightarrow R$ transition. \\
$\omega$ & Immunity period & Fixed steps for the deterministic $R \rightarrow S$ transition. \\
$i$ & Initial seed & Number of agents in state $I$ at $t=0$. \\
$S$ & Time horizon & Total number of iterations defining simulation length. \\ \bottomrule
\end{tabular}
\end{table}

\subsection{Simulation Software}

The simulations were developed in Python (Python 2 \cite{van1995python}, Python 3 \cite{vanrossum_2009_10.5555/1593511}) using an object-oriented programming (OOP) approach\cite{downeyModelingSimulationPython2023}. 

The agent model was implemented as a \textit{Human} class, which allows flexible configuration of experimental conditions. The OOP paradigm also facilitates the construction of agent populations consistent with specific assumptions: individual groups of agents can be generated from a common base (superclass) with modified parameters, or separate derived (subclass) definitions can be created for different agent types.

\begin{figure}[h!]
    \centering
    
    \begin{tikzpicture}[
        node_style/.style={
            rectangle,
            rounded corners,
            thick,
            draw,
            fill=yellow!30,
            text centered,
            minimum height=1cm,
            minimum width=3cm
        },
            node_style_1/.style={
            rectangle,
            rounded corners,
            thick,
            draw,
            fill=blue!30,
            text centered,
            minimum height=1cm,
            minimum width=3cm
        },
        node_style_2/.style={
            rectangle,
            rounded corners,
            thick,
            draw,
            fill=red!30,
            text centered,
            minimum height=1cm,
            minimum width=3cm
        },
        arrow_style/.style={
            -stealth, 
            thick,
            draw
        }
    ]

    \node[node_style_1] (start) {Start};
    \node[node_style, below=0.5cm of start] (CreateEnvironment) {Create Environment};
    \node[node_style, below=0.5cm of CreateEnvironment] (InitializeSimulation) {Initialize Simulation};
    \node[node_style_2, below=0.5cm of InitializeSimulation] (MainSimulationLoop) {Main Simulation Loop};
    \node[node_style, below=0.5cm of MainSimulationLoop] (CreateExperimentSummary) {Experiment Summary};
    \node[node_style_1, below=0.5cm of CreateExperimentSummary] (end) {End};

    \draw[arrow_style] (start) -- (CreateEnvironment);
    \draw[arrow_style] (CreateEnvironment) -- (InitializeSimulation);
    \draw[arrow_style] (InitializeSimulation) -- (MainSimulationLoop);
    \draw[arrow_style] (MainSimulationLoop) -- (CreateExperimentSummary);
    \draw[arrow_style] (CreateExperimentSummary) -- (end);
    
    \end{tikzpicture}

    \caption{Algorithm diagram (system diagram).}
    \label{fig:diagram_algorytmu} 
\end{figure}
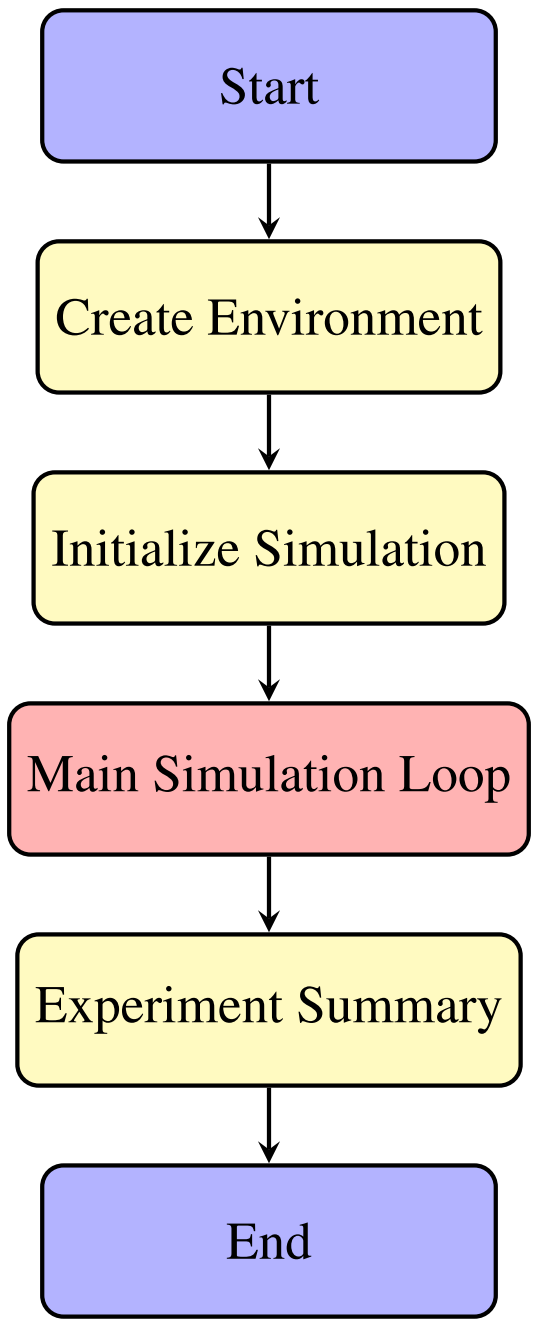

The tasks performed by the system during a single simulation are presented in a diagram (Fig. \ref{fig:diagram_algorytmu}). A more detailed view of the tasks performed in individual stages is presented in the form of pseudocode in Figure (Alg. \ref{alg:algorithm_1}). The pseudocode of the base agent class (named Human) is presented in Figure (Alg. \ref{alg:algorithm_2}).

\begin{algorithm}[H]
\caption{Infection Simulation Algorithm - Short version}
\label{alg:infection_simulation}
\begin{algorithmic}[1]
\Procedure{CreateEnvironment}{}
    \State Define agent object
    \State Set simulation parameters
\EndProcedure

\Statex
\Procedure{InitializeSimulation}{}
    \State Create population of agents
    \State Arrange agents in the environment (randomly or pre-defined)
    \State Select initial group of infected agents
\EndProcedure

\Statex
\Procedure{MainSimulationLoop}{} \Comment{Iterate through time steps $t$}
    \State Move Agents
    \State Adjust infection counters of all infected agents
    \State Check if an agent met someone 
            \If{yes}
                \State Check if infected
                \If{yes}
                    \State Set status to infected
                \EndIf
            \EndIf
            
    \State Save statistics for iteration $t$ \Comment{Numbers of healthy, infected and recovered agents}
\EndProcedure

\Statex
\Procedure{CreateExperimentSummary}{} 
    \State Create graphs and visualizations (e.g., status counts over time)
    \State Save graphs and visualizations to file
    \State Create animations illustrating the dynamics of experiment
    \State Save animations to file
\EndProcedure
\end{algorithmic}
\label{alg:algorithm_1}
\end{algorithm}

\begin{algorithm}[H]
	\caption{Agent object definition - Class Human (Simplified)}
    \label{alg:human_class}
	\begin{algorithmic}[1]
		\State \textbf{CLASS} Human:
		\State \quad \textbf{FIELDS:}
		\State \quad \quad $\text{ID}$ \Comment{Agent id number}
		\State \quad \quad $\text{max\_position}$ \Comment{Grid size}
		\State \quad \quad $\text{position (x, y)}$ \Comment{Agent current position on the grid}
		\State \quad \quad $\text{mobility}$ \Comment{Agent mobility, number of steps per turn}
		\State \quad \quad $\text{infected}$ \Comment{True or False}
		\State \quad \quad $\text{recovered}$ \Comment{True or False}
		\State \quad \quad $\text{counter}$ \Comment{counter - from the moment of infection}
		
		\State \quad \textbf{METHODS:}
		\State \quad \quad Initialize($\text{number}$, $\text{max\_position}$)

        \State \quad \quad Info() \Comment{Basic information about agent state}
		\State \quad \quad Move() \Comment{Change position}
		\State \quad \quad Counter\_Dec() \Comment{decrease infection counter if greater than 0}
		\State \quad \quad Infection() \Comment{Infection! Adjust all parameters}
		\State \textbf{END CLASS}
	\end{algorithmic}
    \label{alg:algorithm_2}
\end{algorithm}

Selected main parameters of computational experiments are presented in Table \ref{tab:parameters}.

\begin{table}[h!]
    \centering
    \caption{Selected main parameters of computational experiments.}
    \label{tab:parameters}
    \begin{tabular}{lllll}
        \toprule
        ID & Parameter & Description \\
        \midrule
        1 & p   & population size (number of agents) \\
        2 & g   & grid (environment) size \\
        3 & s   & iterations (steps of simulation) \\
        4 & i   & number of initially infected agents \\
        5 & m   & mobility (number of steps of a single agent per turn) \\
        6 & rc  & resistance to infection \\
        7 & dpi & image resolution for videos \\
        \bottomrule
    \end{tabular}
\end{table}

In the example simulations listed in \hyperref[sec:supplementary]{Supplementary Material} section, encoded information about selected parameters of the experiment is provided under the visualizations. For instance, the description [sim s20 cb0 95 rc1] refers to a Circuit Breaker simulation (95\% of the population under lockdown), consisting of 20 steps, with agent resistance set to 1. These parameter codes accompany the videos that show simulation results.

\section*{Results}

\subsection*{Experiments Visualizations}

For visualization, the software produces a complete dataset at each iteration of the simulation, including images of the lattice and corresponding graphs. Visualizations were created using the Matplotlib library for static graphics\cite{ref_url_matplotlib} and ImageMagick for animations\cite{ref_url_imagemagick}.

\begin{figure}[H]

\centering 

\includegraphics[width=0.8\textwidth]{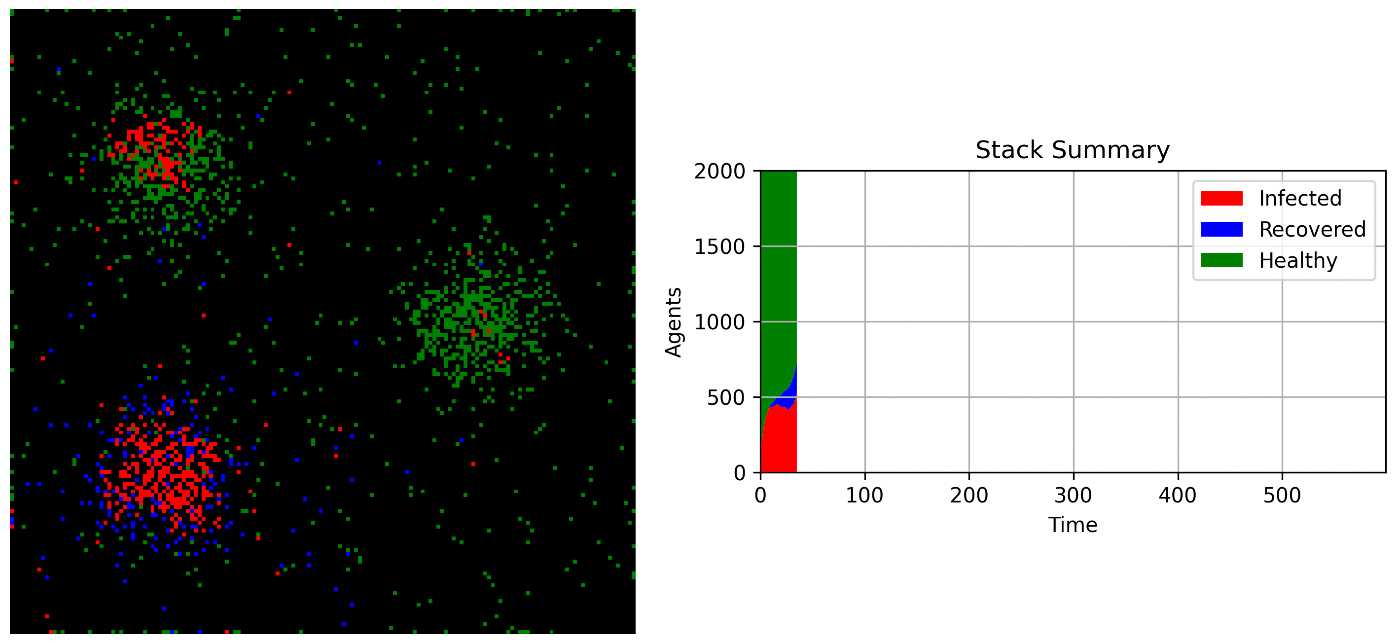}

\caption{Visualization of the "Three Populations" computational experiment (animation availabe on YouTube) \cite{ref_url_wordsdigits_playlists}.} 
\label{fig:visThreePop} 
\end{figure}

Figure (Fig. \ref{fig:visThreePop}) shows the beginning of one of the simulations from the "Three Populations" experiment (simulation step 40 out of 600). On the left is an image of the environment containing three agent populations. At the beginning of the simulation, they are separated from each other. On the right is a graph showing the total number of healthy, infected, and recovered agents.

\subsection*{Links to experiment visualizations } 

Below are selected visualizations from four different computational experiments. Each experiment has its own separate playlist on the YouTube channel.\\

\begin{table}[H]
    \centering
    \caption{COVID-19 Simulation experiments (links to YouTube visualizations)}
    \label{tab:my_table}
    \begin{tabular}{llcl}
        \toprule
        ID & Experiment & Nb of movies & Parameter changed \\
        \midrule
        1 & \href{https://www.youtube.com/playlist?list=PLP-H_lCa0bc7cJBr4ELX2uTU6IycIdRMe}{Mask Effectiveness Experiment} & 3 & probability of spreading virus \\
        2 & \href{https://www.youtube.com/playlist?list=PLP-H_lCa0bc5Wuq0jUXPBWfataQpy84oh}{Circuit Breaker Experiment} & 5 & \% of population under lockdown \\
        3 & \href{https://www.youtube.com/playlist?list=PLP-H_lCa0bc5_TYvTTIDitIhhy9EQLcYd}{Three Populations Experiment} & 2 & number of simulation steps \\
        4 & \href{https://www.youtube.com/playlist?list=PLP-H_lCa0bc7-Wit5_IvvRxjxLiFWPITb}{Mobility Experiment} & 4 & mobility of the agent \\
        \bottomrule
    \end{tabular}
\end{table}

\subsection*{Experiment 1. Mask effectiveness}

The experiment tested the impact of different ways of using masks on the rate of spread of the disease in the population \cite{ref_url_wordsdigits_playlists_mask}. In the initial phase of the epidemic, masks very quickly became unavailable (they were sold out very quickly). As a result, different options for dealing with this situation appeared. Three hypothetical situations were tested: the use of professional masks but used many times ('reusable mask'), the use of masks made by oneself ('homemade mask'), and moving without a protective mask ('no mask'). For the purposes of the simulation, it was assumed that each of the above situations corresponds to a different probability of transmission of the disease between two people in contact. In the case of a "reusable mask", the probability of transmitting the disease was 0.5, in the case of a "homemade mask" 0.8, while in the "no mask" situation the probability was assumed to be 1.0.

\subsubsection*{Results} 
See Supplementary Materials for visualization.

\begin{figure}[H]
  \centering

  \begin{tabular}{cc} 
    \includegraphics[width=0.4\textwidth]{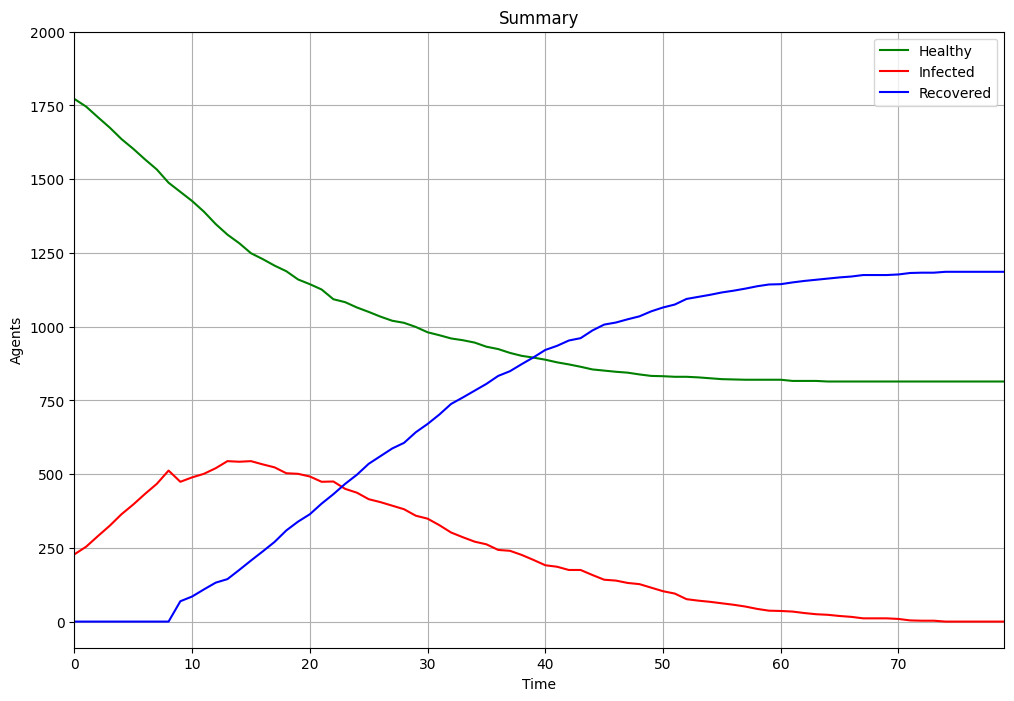} &
    \includegraphics[width=0.4\textwidth]{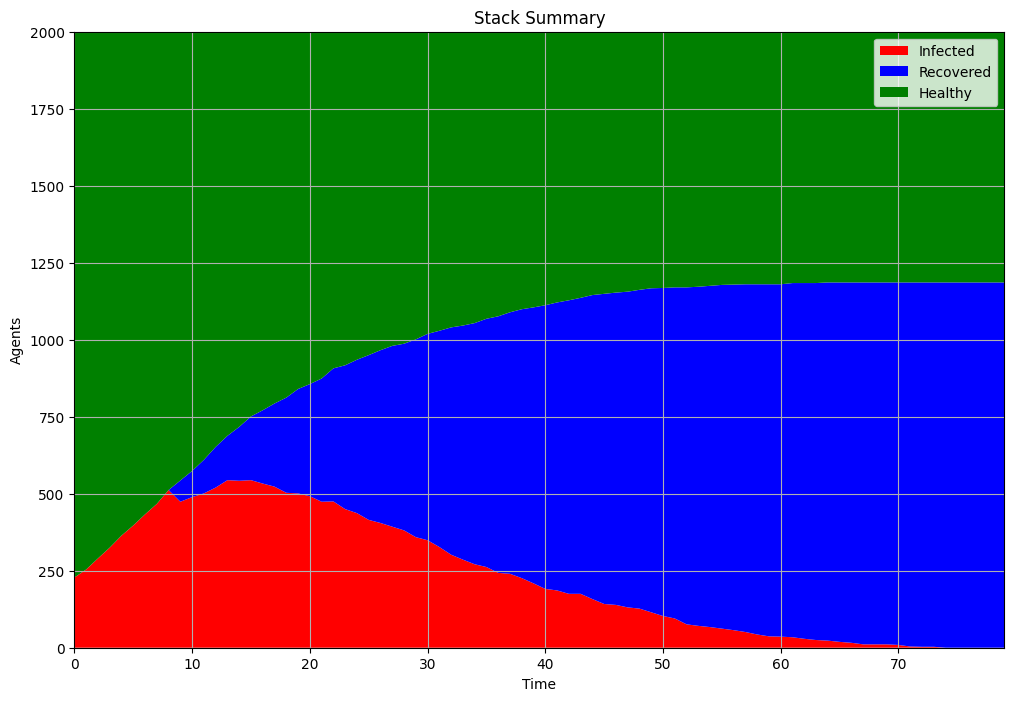}
  \end{tabular}
  \caption{Example "Mask effectiveness" experiment results. normal (left), stacked (right).}
  \label{fig_circuit_breaker}
\end{figure}

The "Mask Effectiveness" experiment investigated how different levels of respiratory protection influence the spread of the virus within a population. By evaluating three hypothetical scenarios—professional reusable masks (transmission probability 0.5), homemade masks (0.8), and a "no mask" control group (1.0)—the simulation demonstrated that mask usage significantly reduces the epidemic peak. The results indicate that the degree of protection is directly correlated with the material quality and its pathogen-filtering capabilities.

\subsection*{Experiment 2. Circuit Breaker}

The term "Circuit Breaker" is the name given by the Singapore government to the strict lockdown measures implemented in response to the COVID-19 pandemic. The term refers to a circuit breaker that cuts off electricity to prevent serious damage. In this context, "Circuit Breaker" aimed to "break" the chain of transmission of the virus, not just slow it down, by drastically limiting social and economic interactions \cite{ref_yt_sg_covid_circuit_breaker}.

The "Circuit Breaker" measures were officially announced on April 3, 2020, and came into effect on April 7, 2020. They were initially scheduled to last until May 4, 2020, but due to the continued rise in cases, they were extended until June 1, 2020. Under "Circuit Breaker," most workplaces, except those providing essential services, were closed, and schools switched to remote learning. Strict restrictions on social gatherings and movement were also in place. On 22 January 2020, Singapore set up a Multi-Ministry Task Force (MTF) to manage the COVID-19 pandemic. The first case of COVID-19 in Singapore was confirmed on January 23, 2020. 

In this experiment, we studied the effect of lockdown on the spread of the disease in the population \cite{ref_url_wordsdigits_playlists_cb}. Singapore was one of the countries where the lockdown was introduced the earliest. It was officially called "Circuit breaker", hence the name of our experiment. The parameter that we tested here was the percentage of the population that was put under lockdown. In the experiment, we compared the following situations when the percentage of the population under lockdown was: 0\%, 25\%, 50\%, 75\%, 95\%.

The simulation was carried out in such a way that for the first period (20 simulation steps), everyone could move freely. Then, we can see a fairly free spread of the disease. After this initial period, a certain percentage of the population is 'frozen', i.e., cannot move (their 'mobility' parameter is set to). This is the part of the population subjected to lockdown. The mobility of society is severely reduced. However, individuals who have freedom of movement can still come into contact with sick individuals and get infected.

\subsubsection*{Results} 
See Supplementary Materials for visualization.

\begin{figure}[H]
  \centering

  \begin{tabular}{cc} 
    \includegraphics[width=0.4\textwidth]{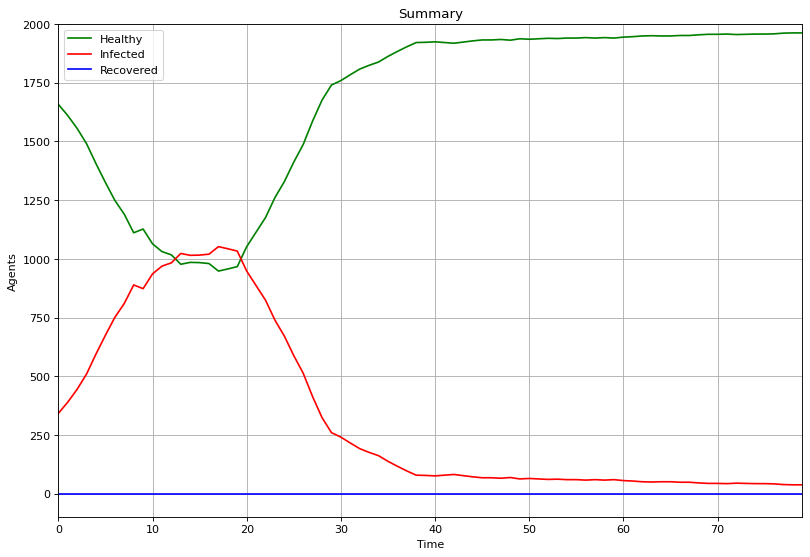} &
    \includegraphics[width=0.4\textwidth]{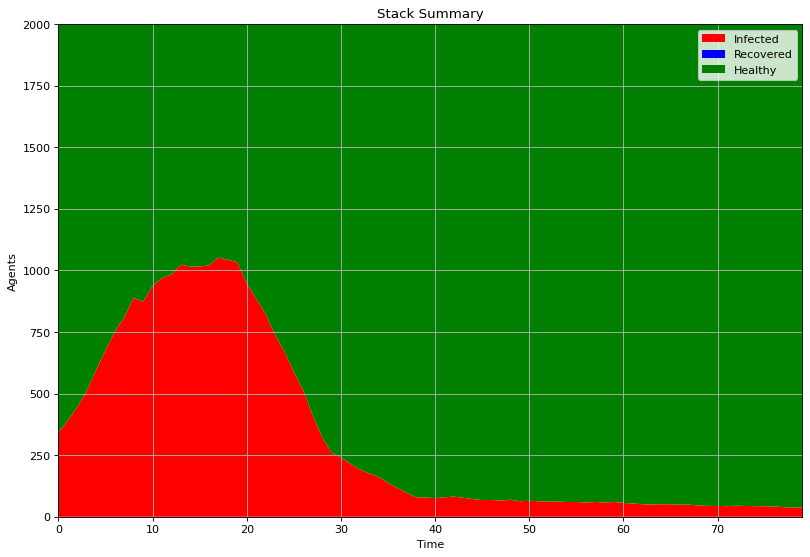}
  \end{tabular}
  \caption{Example "Circuit Breaker" (95\%) experiment results. normal (left), stacked (right).}
  \label{fig_circuit_breaker}
\end{figure}

\begin{figure}[H]
  \centering

  \begin{tabular}{cc} 
    \includegraphics[width=0.4\textwidth]{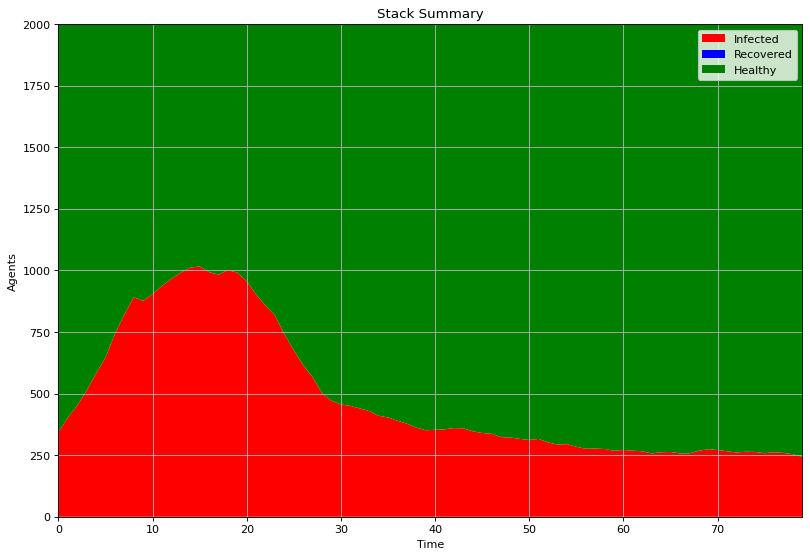} &
    \includegraphics[width=0.4\textwidth]{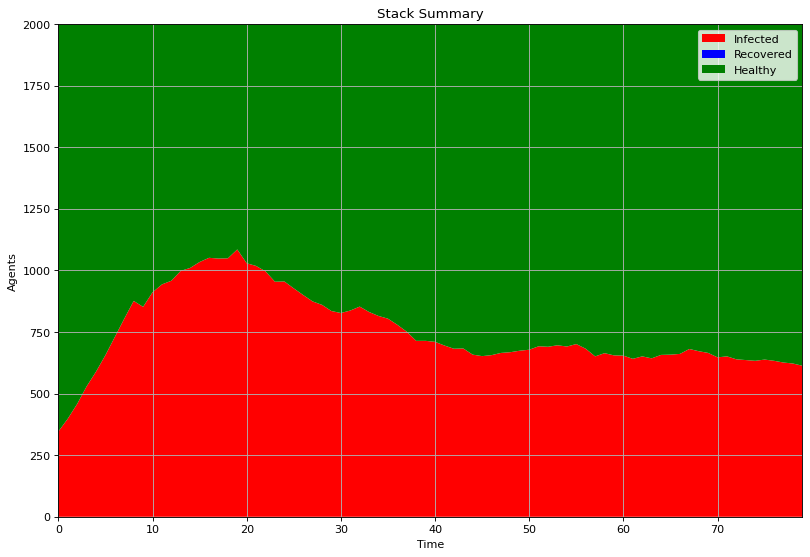} \\
    \includegraphics[width=0.4\textwidth]{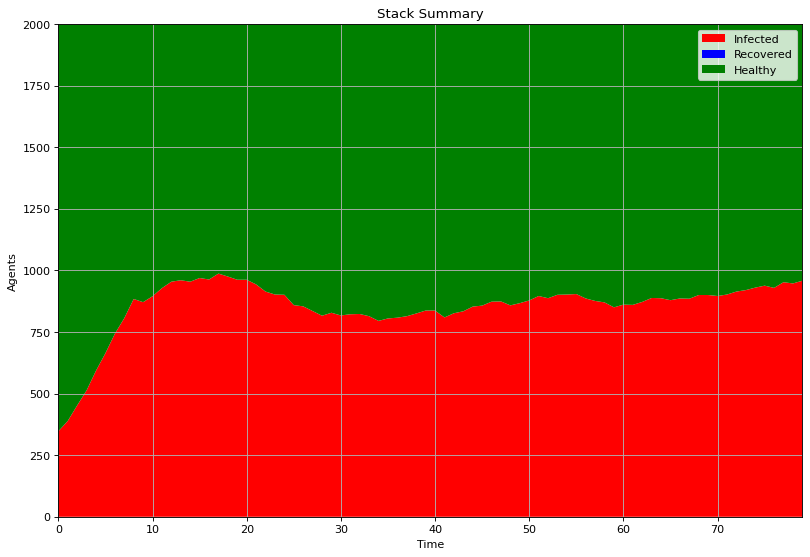} &
    \includegraphics[width=0.4\textwidth]{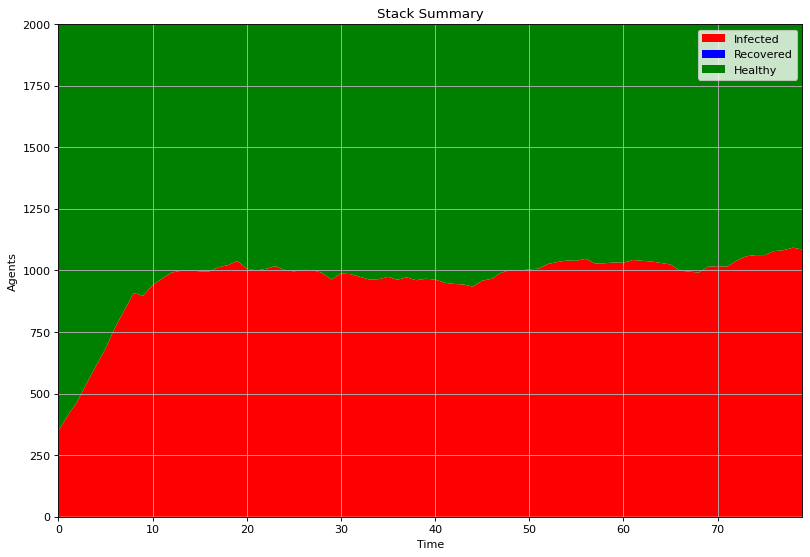} 
  \end{tabular}
  \caption{Example "Circuit Breaker" (75\%, 50\%, 25\%, 0\%) experiment results. normal (left), stacked (right).}
  \label{fig_circuit_breaker_5}
\end{figure}

\begin{figure}[H]
\centering 
\includegraphics[width=0.6\textwidth]{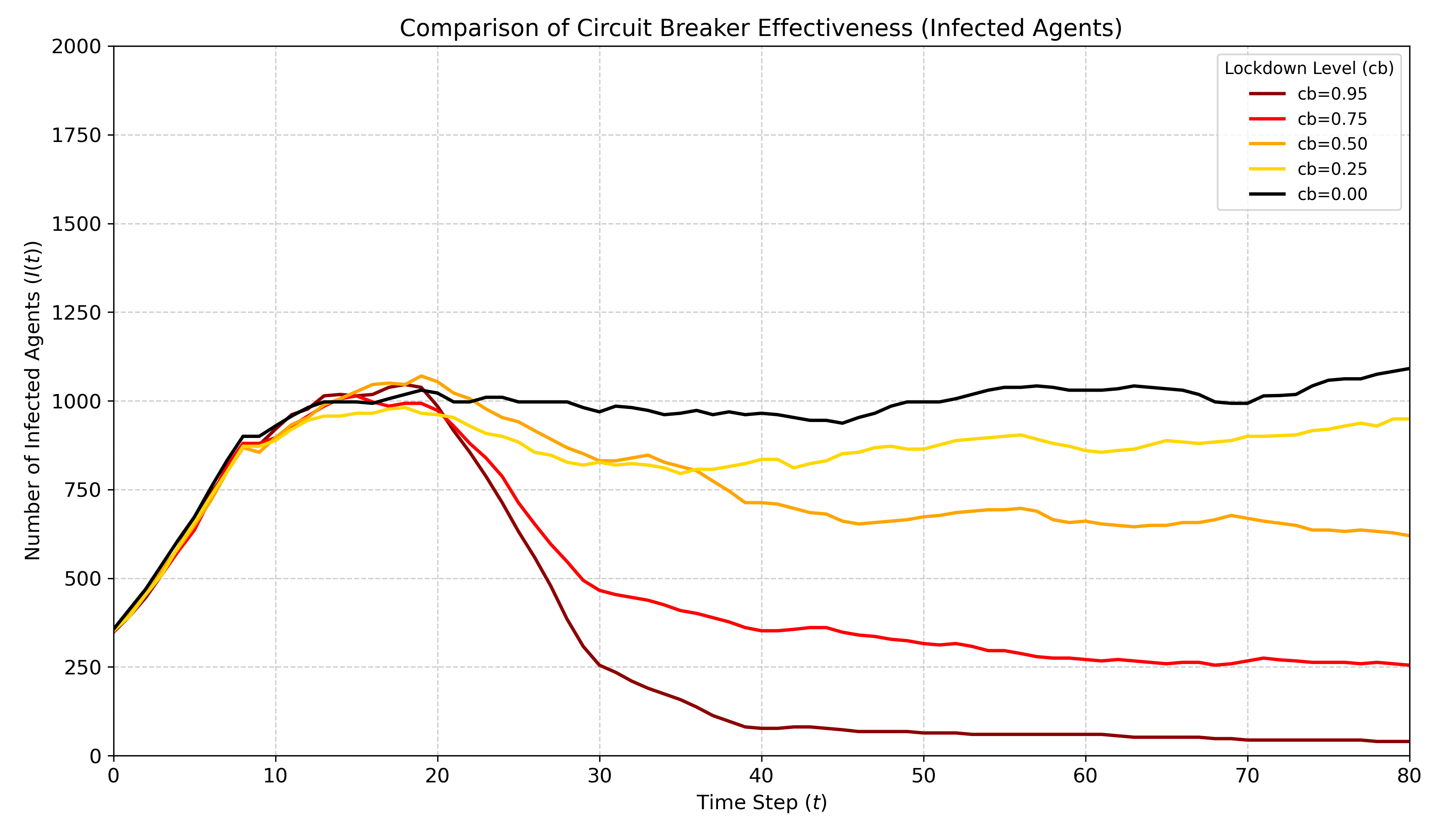}

\caption{Example "Circuit Breaker" experiment results (95\%, 75\%, 50\%, 25\%, 0\%)} \label{fig:cb_comparison}
\end{figure}

Figure \ref{fig:cb_comparison} illustrates the evolution of the infected population under five different lockdown intensities, ranging from no intervention ($cb=0.00$) to strict isolation ($cb=0.95$). Consistent with our experimental design, interventions were implemented following an initial free-growth period.

Table \ref{tab:cb_infection_totals} presents impact of Circuit Breaker intensity on the cumulative disease burden. Values represent the total number of infected individuals (the area under the I(t) curve) over the 81-step simulation period.

\begin{table}[h]
\centering
\caption{Comparison of total infection burden across different Circuit Breaker intensity levels.}
\label{tab:cb_infection_totals}
\begin{tabular}{|c|c|}
\hline
\textbf{Lockdown Intensity} & \textbf{Total Infections} \\ \hline

0.95 & 26,914 \\ \hline
0.75 & 39,524 \\ \hline
0.50 & 60,948 \\ \hline
0.25 & 68,960 \\ \hline
0.00 & 77,651 \\ \hline
\end{tabular}
\end{table}

\begin{figure}[H]
\centering 
\includegraphics[width=0.6\textwidth]{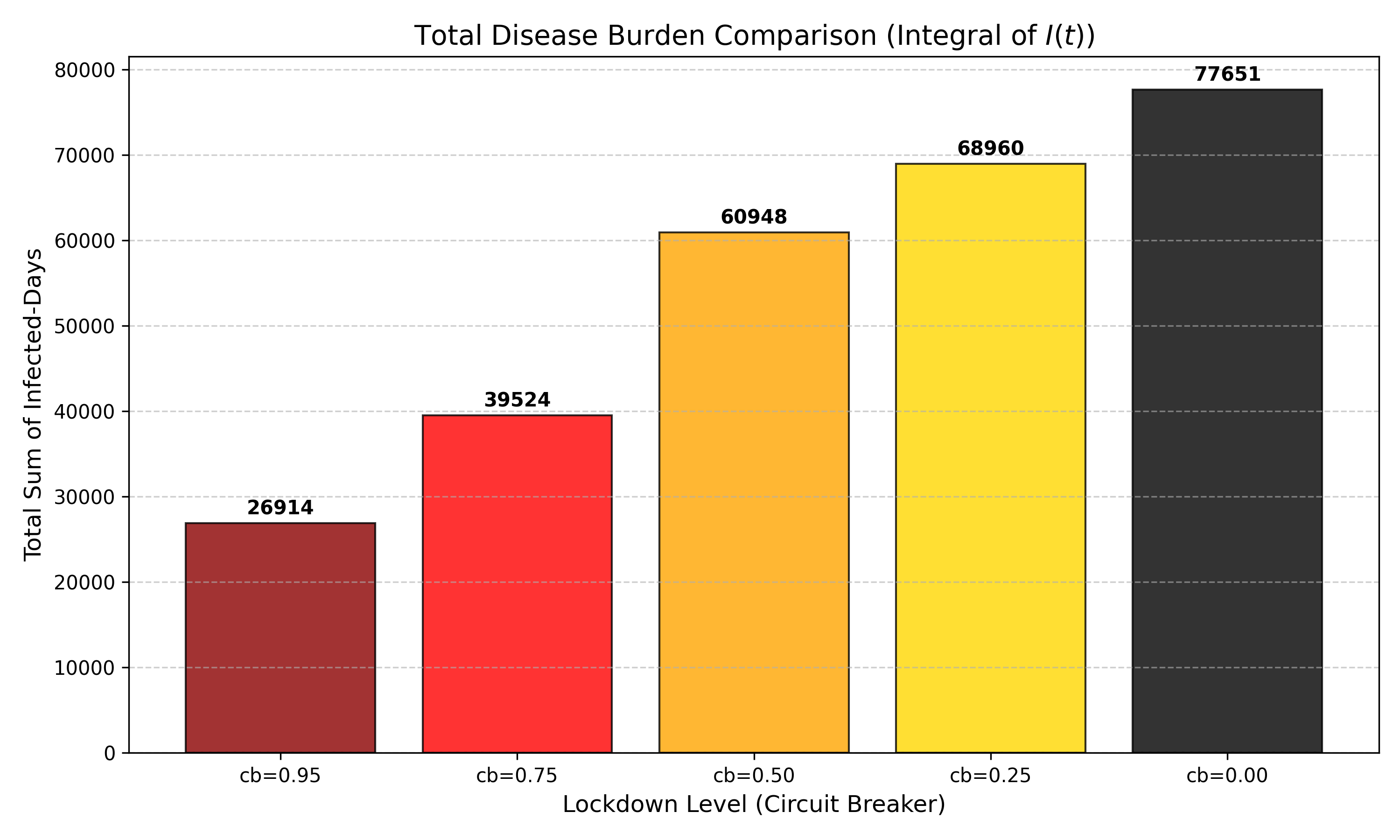}

\caption{Comparison of total infection burden across different Circuit Breaker intensity levels (95\%, 75\%, 50\%, 25\%, 0\%).} \label{fig:cb_comparison}
\end{figure}

Our results demonstrate a non-linear relationship between the lockdown percentage and the final epidemic outcome. While all scenarios experience a similar initial peak ($I \approx 1000$), the introduction of strict measures ($cb \ge 0.75$) leads to a significant "breaking" of the transmission chain, reducing the active cases to a near-zero baseline by $t=80$. In contrast, lower intensity measures ($cb \le 0.50$) fail to suppress the virus effectively, resulting in a high-density endemic state where the number of infected agents remains stable or continues to oscillate due to waning immunity.

This experiment explored the impact of lockdown intensity on breaking the chain of viral transmission. By testing population isolation levels of 0\%, 25\%, 50\%, 75\%, and 95\%, the study revealed a non-linear relationship between the percentage of the population under lockdown and the final epidemic outcome. A critical finding is that a threshold of at least 75\% population isolation is required to effectively "break" the infection chain; interventions below 50\% fail to suppress the virus effectively, leading to stable endemic states or continued oscillations due to waning immunity.

\subsection*{Experiment 3. Mobility}

In this experiment, we studied the influence of the mobility of individuals in the population on the course of the disease in the population \cite{ref_url_wordsdigits_playlists_mobility}. In our simulations, the mobility of an individual is described by the parameter 'mobility', which can have values: 1, 2, 5, 10. It can be observed that mobility affects the rate of growth of the number of infected people ('Infected') and their total number. However, it has no major influence on the duration of the 'epidemic'.

\subsubsection*{Results} 
See Supplementary Materials for visualization.

\begin{figure}[H]
  \centering

  \begin{tabular}{cc} 
    \includegraphics[width=0.4\textwidth]{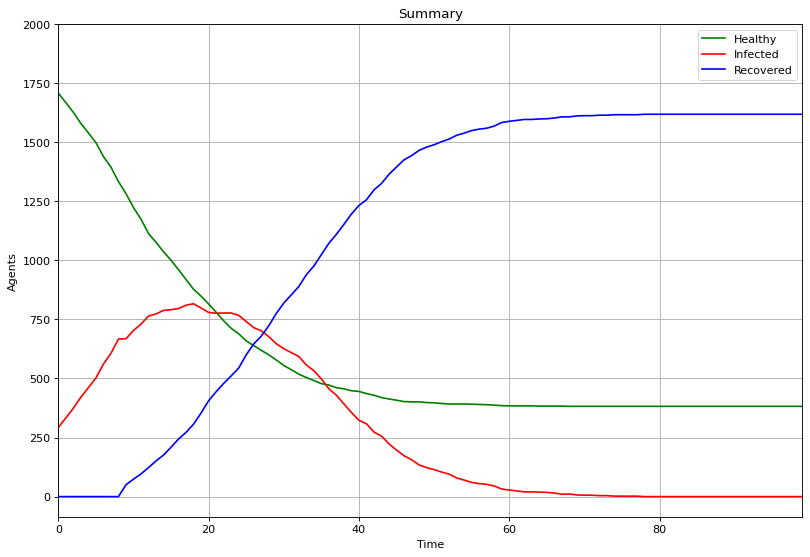} &
    \includegraphics[width=0.4\textwidth]{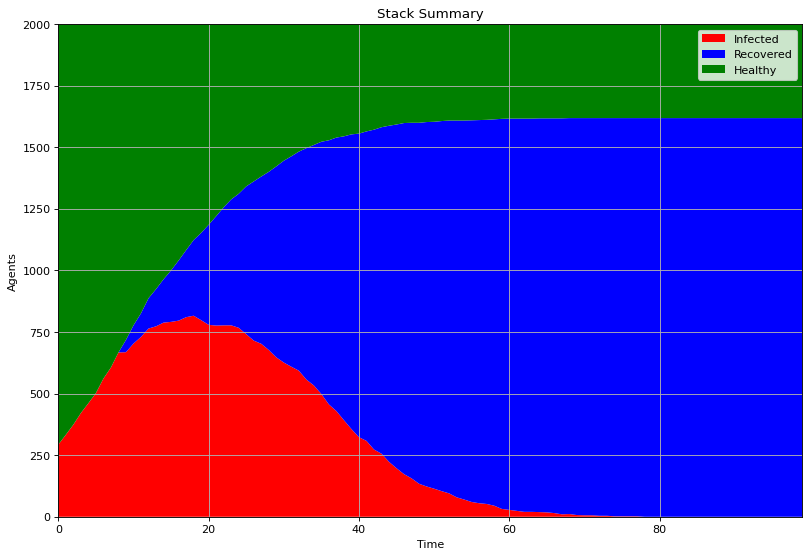}
  \end{tabular}
  \caption{Example "Mobility" experiment results. normal (left), stacked (right).}
  \label{fig_mobility}
\end{figure}

Summary. The "Mobility" experiment assessed how individual movement speed, defined as the number of spatial steps per simulation tick, affects infection dynamics. By varying the mobility parameter (values of 1, 2, 5, and 10), the results showed that increased mobility directly correlates with a faster growth rate of the infected population. However, the simulation also indicated that individual mobility has a limited impact on the overall duration of the epidemic.

\subsection*{Experiment 4. Three Populations}\label{section:three_pop}

The experiment concerns chaotic behavior in epidemic dynamics. The metapopulation model used here describes the dynamics of a population that is divided into smaller, partially isolated subpopulations ("patches" or "islands") between which some migration or contact occurs.

In this \href{https://www.youtube.com/playlist?list=PLP-H_lCa0bc5_TYvTTIDitIhhy9EQLcYd}{Three Populations} \cite{ref_url_wordsdigits_playlists_threepop} experiment, three subpopulations, each with its own rapid internal dynamics and connected to the other two through a slower transmission process (migration, intergroup contact). As a result, we can observe complex and often unpredictable epidemic trajectories (waves of disease that appear at different times, with different amplitudes in each subpopulation).

The main idea behind the development of this experiment was to recreate the effect of successive waves of infections (epidemic waves). As a result of various trials, we found that one of the simplest and at the same time giving a lot of room for experimentation (simulation) models is a model based on three loosely connected populations. It is a model inspired to some extent by the well-known so-called three-body problem. In its original form, the term "three-body dynamics" refers to the problem of gravitational motion of three objects in classical physics. It is a chaotic movement, and there is no general analytical solution.

There are some key features of the "three-body problem" that can be found in epidemiology [CITE]. These are:

\begin{enumerate}
\item Interaction. In physics, bodies interact gravitationally. In epidemiology, populations (e.g., susceptible S, infected I, recovered R; or different social groups, geographic regions, current virus variants) interact with each other through pathogen transmission, variable social behavior, or health policies.
\item Non-linearity. The equations describing the three-body problem are nonlinear, which leads to complex and often unpredictable behavior (called chaotic behavior). In epidemiology, the dynamics of infectious diseases are also highly non-linear (e.g., the number of new infections depends on the product of the number of susceptible and infected, rather than a simple sum). This non-linearity can lead to phenomena such as epidemic waves, rapid increases and decreases in the number of infected people.
\item Deterministic chaos. Small changes in initial conditions can lead to drastically different results over the long term. In epidemic modelling, small differences in parameters (e.g., virus reproduction rate, vaccination effectiveness, implemented restrictions) can lead to completely different epidemic trajectories.
\end{enumerate}

The principles of nonlinear interactions and complex behavior resulting from the interaction of many elements (populations) are, in our opinion, (absolutely) crucial in modeling and understanding the dynamics of epidemics. Epidemiological models often operate on three or more interacting populations, and their behavior can exhibit chaotic features, similar to the physical three-body problem.

In the classical SIR model \cite{barratDynamicalProcessesComplex2008}, the dynamics between these three populations are described by a system of differential equations, with individuals moving from one group to another. This is a classic example of modeling the interaction of three "bodies" (populations) in the context of an epidemic.

\subsubsection*{Results} 
See Supplementary Materials for visualization.

\begin{figure}[H]
  \centering

  \begin{tabular}{cc}

    \includegraphics[width=0.4\textwidth]{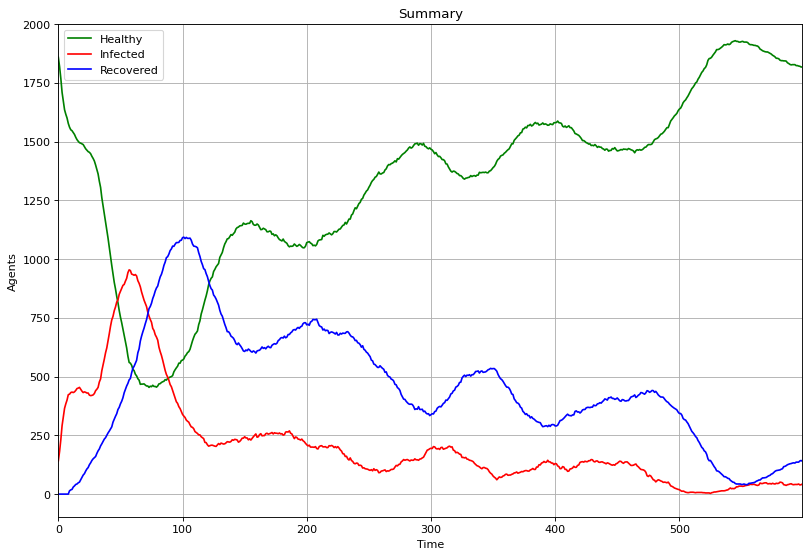} &
    \includegraphics[width=0.4\textwidth]{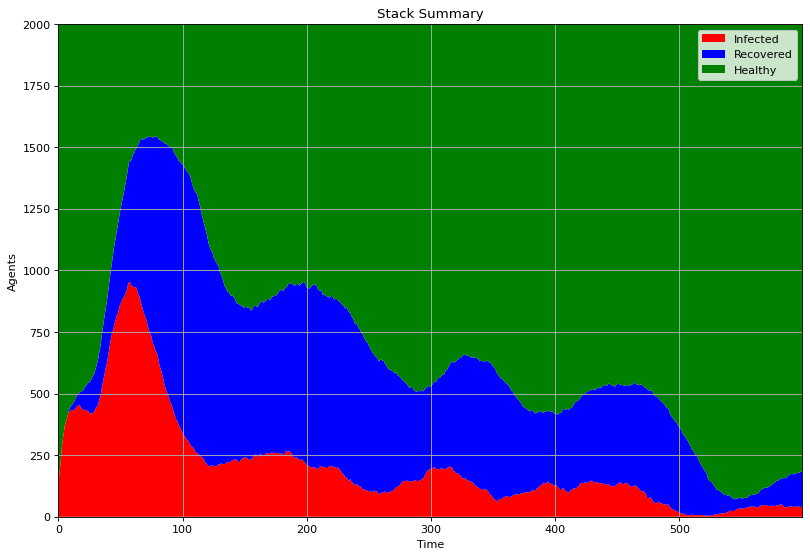}
  \end{tabular}
  \caption{Example "Three Populations" experiment results.}
  \label{fig_three_populations}
\end{figure}

\begin{figure}[H]
\centering 

\includegraphics[width=0.5\textwidth]{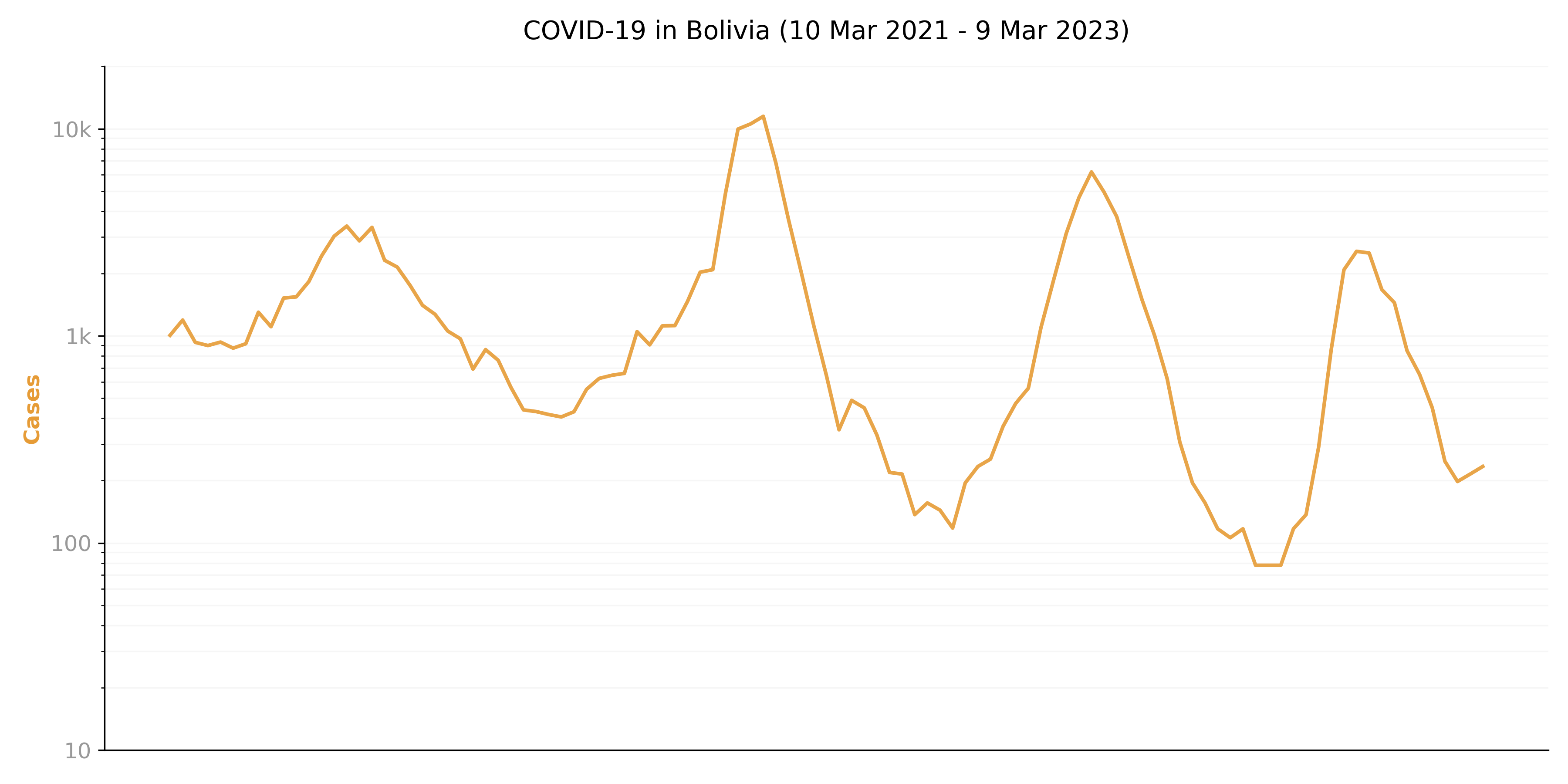}
\caption{Empirical COVID-19 transmission trajectory in Bolivia from March 2021 to March 2023. The chart illustrates a non-linear, multi-wave pattern that serves as a real-world reference for the 'Three Populations' experiment. (Source: Own elaboration based on Johns Hopkins University data \cite{JHU2026Bolivia}).} \label{fig:boliwia_rekonstrukcja}
\end{figure}

A particularly significant result of our study is the 'Three Populations' experiment, which demonstrates how interactions between saturated and susceptible populations can generate chaotic, multi-wave epidemic scenarios. This finding is strongly reflected in empirical data, as exemplified by the COVID-19 trajectory in Bolivia (Figure \ref{fig:boliwia_rekonstrukcja}, based on JHU data \cite{JHU2026Bolivia}). The Bolivian infection curve, characterized by a series of prominent peaks occurring at irregular intervals, bears a striking resemblance to the patterns generated by our model in an in-silico environment. This similarity suggests that accounting for metapopulation dynamics and agent migration is essential for understanding and forecasting the long-term progression of pandemics in geographically diverse regions.

Inspired by the physical "three-body problem," the "Three Populations" experiment utilized a metapopulation model to recreate the phenomenon of successive epidemic waves. The scenario involved three loosely connected subpopulations with rapid internal dynamics and slower inter-group transmission through migration, which resulted in complex, chaotic, and multi-wave trajectories with varying amplitudes. These generated patterns bear a striking resemblance to real-world empirical data, such as the COVID-19 trajectory in Bolivia, underscoring the importance of metapopulation dynamics and agent migration for accurate long-term forecasting.

\subsection*{Experiments Summary}

\subsubsection*{Description}

\begin{table}[h]
\centering
\caption{Summary of Computational Experiments and Results.}
\label{tab:experiment_summary}
\begin{tabular}{@{}llclp{6cm}@{}}
\toprule
\textbf{ID} & \textbf{Experiment} & \textbf{Parameter} & \textbf{Values} & \textbf{Main Observations} \\ \midrule
1 & Mask Effectiveness & $\beta$ & 0.5, 0.8, 1.0 & Masks significantly reduce the epidemic peak; reusable and homemade masks offer varying protection levels. \\ \addlinespace
2 & Circuit Breaker & Lockdown \% & 0\%--95\% & High lockdown rates (75--95\%) are essential to "break" the transmission chain effectively. \\ \addlinespace
3 & Mobility & $m$ & 1, 2, 5, 10 & Increased mobility correlates with a faster infection growth rate but has limited impact on the total epidemic duration. \\ \addlinespace
4 & Three Populations & Metapopulation & Clusters & Emergence of chaotic, multi-wave trajectories driven by loosely connected subpopulations. \\ \bottomrule
\end{tabular}
\end{table}

\newpage

\section*{Discussion}

This work developed and implemented a proprietary multi-agent simulation system designed to explore epidemic scenarios in a secure in-silico environment. The model is based on a rigorous formal foundation, utilizing a modified SIRS paradigm, in which autonomous agents transition between states of susceptibility, infection, and recovery based on precisely defined stochastic and deterministic rules. The entire architecture was implemented in Python using object-oriented programming, allowing for high data granularity and tracking interactions at the individual level in a discrete two-dimensional space.

The conducted research provided significant evidence of the nonlinear nature of virus transmission dynamics in response to various intervention strategies. A key achievement was the demonstration that the effectiveness of a "circuit breaker" (lockdown) strategy depends on exceeding a critical threshold of population isolation. Simulation results suggest that only restrictions covering at least 75\% of the population lead to a permanent break in the chain of infection. Additionally, by introducing the innovative "Three Populations" experiment, inspired by the physical three-body problem, it was possible to recreate complex, multi-wave epidemic trajectories of a chaotic nature, which is an important step towards modeling metapopulation dynamics in real pandemic conditions.

Although the model is quite versatile and allows for extensive modifications to the experimental conditions, it also has certain limitations resulting from the model's assumptions. We also made some simplifications in the presented studies and simulations. The main goal at this stage of work was to verify the model's usefulness in simulating various scenarios.

Population homogeneity. Although the model allows for the definition of arbitrary subpopulations, current experiments largely assume similar baseline parameters for all agents. In reality, factors such as age, comorbidities, and varying levels of compliance with sanitary recommendations significantly influence the trajectory of the epidemic.

Simplified agent mobility. Agent movement in the simulation is based on stochastic processes within a two-dimensional lattice of 200x200 cells. The model does not account for complex social structures, such as households, workplaces, or schools, which in reality determine the network of contacts. These issues will be addressed in our subsequent research.

These limitations constitute a starting point for further work, which plans to transition from a 2D grid-based model to advanced network models (ABNM) \cite{edenAgentbasedEvolvingNetwork2021}, which allow for a better representation of the structure of social connections. Developing the model in this direction will also enable us to analyze phenomena using the mathematical framework appropriate for network science.

\section*{Future Work}

In future work on this model, we plan several paths that we would like to explore. 

One of them is to compare the results obtained in the agent-based simulation with the results obtained by classical compartmental models, such as the SIR model and to compare the simulation results with epidemiological data from various countries.  By utilizing epidemiological data, it is then possible to adjust both the model parameters and the functions used to transform the agent's state, thereby improving the alignment of the simulation with the data. This would enhance the model's predictive power in the context of future epidemics. 

The second is the use of models based on complex networks. These types of simulations are called Agent-based network modeling (ABNM) \cite{edenAgentbasedEvolvingNetwork2021}. Network science provides a formal framework for analyzing relationships between objects. In epidemiology, a network is a graphical representation of these relationships, where nodes (vertices) represent entities (e.g., people, organizations, etc.) and edges (links) represent connections that enable disease transmission. This discipline draws on graph theory and the social sciences to describe the structure of interactions.

It will consist of replacing the current environment based on a two-dimensional lattice with graphs modeling the connections in a social network. We find it particularly interesting to study the spread of diseases in a network divided into partially separated modules (called groups, clusters, or communities). This will allow us to study similar phenomena to those that took place in the experiment in which we studied the spread of disease in several populations ("Three Populations" experiment). However, using a network model will give us greater possibilities of controlling the experiment.

\begin{figure}[H]
\centering 
\includegraphics[width=0.6\textwidth]{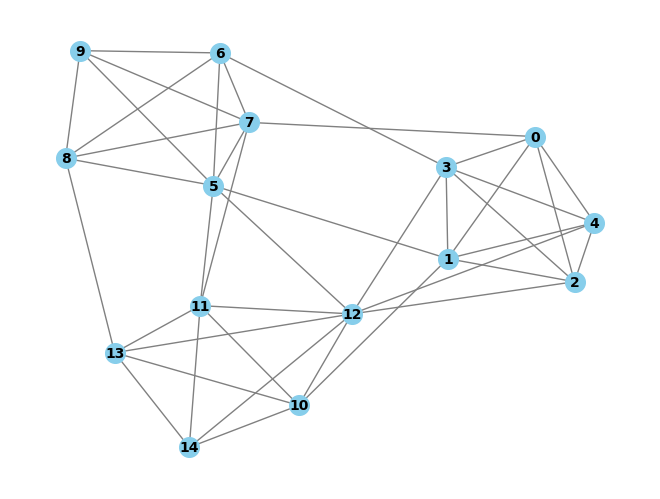}
\caption{Three simple cliques.} \label{fig:three_simple_cliques}
\end{figure}

The figure below shows a simplified, illustrative version of a network composed of three cliques representing subpopulations (Fig. \ref{fig:three_simple_cliques}). As with agent-based simulations, a single agent can represent a person, an organization, or an institution (e.g., a hospital or other public health institution).

We believe this dual approach will allow for more realistic modeling of epidemics. First, network science allows for a more precise representation of the structure of contact opportunities (this is the domain of network science). Second, agent-based modeling will allow for simulating the autonomous and heterogeneous behavior of entities operating within this structure.

\section*{Supplementary Materials} 
\label{sec:supplementary}

\subsection*{Multimedia Supplementary Material: In-silico Visualization}
The following animations, recorded during the initial model validation phase, demonstrate the emergence of complex epidemic trajectories described in Experiments 1--4. These visualizations illustrate the spatial dynamics of agent interactions and provide insight into the effectiveness of various intervention strategies.

\textbf{Access:}
All simulation videos are available on the \textit{wordsdigits1682} YouTube channel:
\begin{itemize}
    \item \textbf{Channel Home:} \url{https://www.youtube.com/@wordsdigits1682}
    \item \textbf{Direct Experiment Playlists:} 
    \begin{itemize}
        \item \href{https://www.youtube.com/playlist?list=PLP-H_lCa0bc7cJBr4ELX2uTU6IycIdRMe}{Mask Effectiveness Experiment} --- Impact of varying transmission probabilities on the rate of spread.
        \item \href{https://www.youtube.com/playlist?list=PLP-H_lCa0bc5Wuq0jUXPBWfataQpy84oh}{Circuit Breaker Experiment} --- Analysis of population lockdown percentages as a mitigation strategy.
        \item \href{https://www.youtube.com/playlist?list=PLP-H_lCa0bc5_TYvTTIDitIhhy9EQLcYd}{Three Populations Experiment} --- Visualization of multi-wave trajectories and chaotic interactions within metapopulations.
        \item \href{https://www.youtube.com/playlist?list=PLP-H_lCa0bc7-Wit5_IvvRxjxLiFWPITb}{Mobility Experiment} --- Influence of individual agent movement speed on disease dynamics.
    \end{itemize}
\end{itemize}

%\section*{Acknowledgements}

%Acknowledgements should be brief, and should not include thanks to anonymous referees and editors, or effusive comments. Grant or contribution numbers may be acknowledged.

%\section*{Author contributions statement}

%Must include all authors, identified by initials, for example:
%A.A. conceived the experiment(s),  A.A. and B.A. conducted the experiment(s), C.A. and D.A. analysed the results.  All authors reviewed the manuscript. 

\bibliography{sample}

\end{document}